\pdfoutput=1
\documentclass[conference,letterpaper]{IEEEtran}
\usepackage[T1]{fontenc}
\usepackage[utf8]{inputenc}
\usepackage{cite}
\usepackage[hyphens]{url}
\usepackage{amssymb}

\usepackage{graphicx,booktabs,tabularx,amsmath,algorithm,algpseudocode,enumitem}
\usepackage{xspace}

\usepackage[most]{tcolorbox}
\usepackage[hidelinks]{hyperref}
\newcounter{observation}
\newcommand{\observation}[1]{\refstepcounter{observation}%
  \begin{tcolorbox}[colback=gray!8,colframe=black!60,boxrule=0.4pt,
    arc=1pt,left=4pt,right=4pt,top=3pt,bottom=3pt,
    before skip=6pt,after skip=6pt]
  \textbf{Observation \theobservation.} #1
  \end{tcolorbox}}
 
\newcommand{\name}{\textsc{Wayfarer}\xspace} 

\begin{document}

\title{\name: Sharing Initialized Function State Across Hosts with CXL Pooled Memory}

\author{
\IEEEauthorblockN{Igjae Kim}
\IEEEauthorblockA{KAIST\\
ijkim@casys.kaist.ac.kr}
\and
\IEEEauthorblockN{Hongjin Kim}
\IEEEauthorblockA{KAIST\\
hjkim@casys.kaist.ac.kr}
\and
\IEEEauthorblockN{Kwanghoon Choi}
\IEEEauthorblockA{KAIST\\
khchoi@casys.kaist.ac.kr}
\and
\IEEEauthorblockN{Minho Ha}
\IEEEauthorblockA{SK hynix Inc.\\
minho1.ha@sk.com}
\and
\IEEEauthorblockN{Jaehyuk Huh}
\IEEEauthorblockA{KAIST\\
jhhuh@kaist.ac.kr}
}

\maketitle

\begin{abstract}

Serverless platforms avoid cold starts by keeping warm instances. But a warm instance's initialized state lives on one host. Requests must either go to that host and concentrate load, or pay a cold start elsewhere. CXL pooled memory could let every host start a function from one shared snapshot, but this raises three problems that existing serverless systems do not address. Hosts on a CXL pool do not see each other's cache updates, so a host may read a stale or half-written snapshot. A snapshot holds the process but not the files that initialization created, so the restored function fails when it opens them. And starting from a snapshot costs more time and memory for some functions than for others, so no single policy fits all.

We present \name, a serverless system that makes initialized state a shared resource over real CXL pooled memory. Each function is captured once as a snapshot that includes its initialized files. \name publishes the snapshot once and reads it only, so hosts share it safely without hardware coherence, and any host restores the function from the pool without copying files. \name measures, per function, the cost of restoring a snapshot and of reusing another function's idle sandbox, and lets the function's latency SLO decide how each request is served and which idle instances to keep. On a real multi-host CXL pooled memory prototype, \name keeps over 4$\times$ fewer instances and up to 27\% less local memory than the state-of-the-art system, while reducing tail latency by up to 4.3$\times$ without sacrificing SLO satisfaction.

\end{abstract}
 
\section{Introduction}
\label{sec:introduction}

Serverless computing provides elastic execution by creating and reclaiming function instances in response to demand~\cite{serverless,xfaas,firecracker}. This elasticity, however, comes at the cost of cold starts. When a request cannot find an idle instance of its function, the platform must create a sandbox, start the language runtime, load the function and its dependencies, and initialize the application before serving the request~\cite{sock,seuss,catalyzer,reap}. For short-running functions, this initialization can dominate end-to-end response time~\cite{serverless,catalyzer,faasnap}. Existing serverless systems therefore retain idle instances or proactively pre-warm new ones, trading memory capacity for lower startup latency~\cite{serverless,faascache,icebreaker,drops,rainbowcake,pronghorn}.

However, initialized state is tied to the host that created it, creating a fundamental trade-off between locality and load balance~\cite{palette,hermod,dirigent}. Directing requests to hosts with warm instances avoids cold starts but concentrates load, while spreading requests across hosts improves balance at the cost of more cold starts. Our trace analysis~\cite{serverless,harvested} also shows substantial state duplication~\cite{medes,flame}: resident instances peak at 7,818 for only 451 distinct functions, and 76.4\% of instance creations are scale-outs while another instance of the same function is already running.

CXL pooled memory~\cite{cxl,pond,directcxl,demystifying_cxl} can break this coupling by making initialized state accessible across hosts. A function can be captured once as a shared snapshot and restored on any host~\cite{trenv,cxlfork,mitosis}, allowing requests to follow available resources rather than warm-instance locations. Copy-on-write keeps instance modifications private, while idle instances can be released and restored on demand, reducing local DRAM consumption.

However, process snapshots alone are insufficient for cluster-wide restoration. First, CXL pools without cross-host hardware coherence~\cite{cxl_spec,cxlshm,tigon,megalon,cxlalloc} require explicit coordination to prevent incomplete or stale snapshot reads. Second, initialization creates and modifies files—including dependencies, runtime caches, and application-generated data—that must accompany the process snapshot~\cite{lambda_container_loading,dadi,rainbowcake}. Existing pooled-snapshot systems~\cite{trenv,cxlfork} assume these files are already present at the destination, while fetching them through a network filesystem adds remote accesses to the critical path.

Finally, snapshot-backed execution has function-dependent memory and performance costs. Depending on its latency SLO, a function may tolerate restoration into a new sandbox~\cite{reap,faasnap,fireworks,groundhog,mitosis}, require faster repurposing of an existing sandbox~\cite{pagurus,trenv}, or need a dedicated warm instance~\cite{faascache,icebreaker}. Exploiting pooled snapshots therefore requires not only complete and consistent restoration, but also function-aware scheduling that selects provisioning and retention policies according to each function's SLO~\cite{sequoia,aquatope,cidre}.

We present a serverless system that makes initialized function state a shared, rack-wide resource over CXL pooled memory. \name combines process and filesystem restoration with function-aware scheduling through three key designs.
First, a per-host CXL arbitrator enables snapshot sharing across non-coherent CXL hosts by enforcing a single-writer, immutable-snapshot protocol: one host exclusively builds and publishes a snapshot, after which all hosts access it read-only while keeping instance modifications private. Explicit cache flush and invalidation at publication and first access ensure consistent sharing without cross-host hardware coherence.

Second, FS-template shares initialized filesystem state together with process memory. It separates the filesystem into a local immutable runtime image, initialized files in CXL pooled memory, and per-instance modifications in local DRAM. Initialized files are built directly in the CXL layer and sealed with the process snapshot, allowing a restoring host to map them directly from the pool without copying or staging files.

Third, a function-aware scheduler provisions and retains instances based on latency SLOs. It measures the provisioning and first-execution costs of restore and repurposing to determine which methods each function can afford. Functions that tolerate restore can release idle instances, those that require repurposing rely on donor sandboxes, and those that tolerate neither retain warm capacity. For each request, the scheduler uses its remaining deadline to choose among waiting for a warm instance, repurposing, and restore.

We implement \name on a real multi-host serverless prototype with CXL pooled memory, integrating snapshot coordination, FS-template, and function-aware scheduling into OpenWhisk~\cite{openwhisk}. Our end-to-end evaluation with 135 functions shows that \name keeps over 4$\times$ fewer instances and up to 27\% less local memory than the state-of-the-art pooled-snapshot system~\cite{trenv}, while reducing P99 response latency by up to 4.3$\times$ without sacrificing SLO satisfaction. By making initialized process and filesystem state available across hosts, \name enables load-balanced placement without rebuilding function state and releases idle instances whenever their SLOs permit.

In summary, this paper makes the following contributions:
\begin{itemize}

\item We identify the locality–load-balance trade-off imposed by host-local initialized state and show how CXL pooled snapshots can decouple function placement from the location of warm instances while reducing the need to retain idle instances.

\item We design cluster-wide serverless snapshots over a real non-coherent CXL pooled memory, using an immutable, single-writer publication protocol to safely share initialized state across hosts.

\item We introduce FS-template, which combines process and filesystem restoration so that initialized files can be directly shared from CXL memory without destination-side staging.

\item We develop a function-aware scheduler that selects among warm reuse, delayed warm start, repurposing, and restore, and uses the same function-specific costs to determine which warm instances should be retained.

\end{itemize}

\section{Background}
\label{sec:background}

\subsection{CXL Pooled Memory}
\label{sec:background-cxl}

Compute Express Link (CXL) is a PCIe-based interconnect for
load/store access to device memory~\cite{cxl_spec,cxl}. A
\emph{CXL memory pool} attaches such memory to several
hosts~\cite{jain2024cxlsharing,directcxl}. Beyond adding
capacity~\cite{pond}, a pool can be \emph{shared}: several hosts
map the same region at once, so state that one host has built can
be reused by others without being rebuilt or copied. The price is
latency: a pool access costs several times a local DRAM
access~\cite{demystifying_cxl}.

\begin{figure}[t]
  \centering
  \includegraphics[width=\columnwidth]{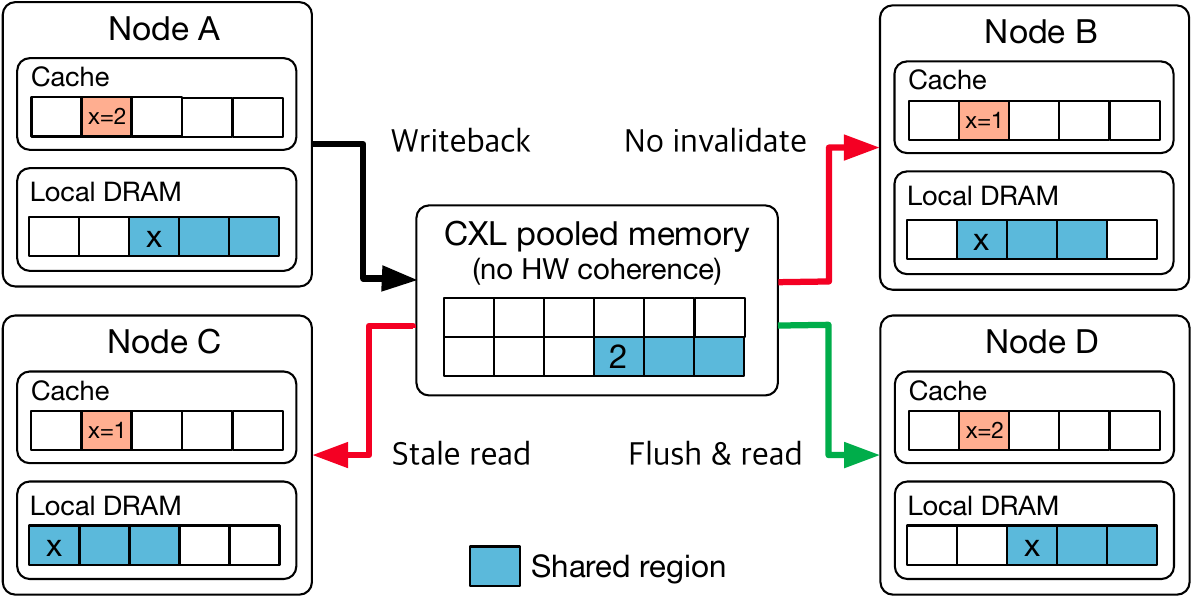}
  \caption{Shared CXL memory without cross-host coherence. After
    Node A writes back its update, Node C keeps reading the stale
    value from its own cache, while Node D invalidates its copy
    first and observes the update.}
  \label{fig:cxl-non-coherent-pool}
\end{figure}

Hardware coherence across hosts is hard to provide. CXL 3.0
defines it, but the cost of snoop filters limits it to a small
region, if any~\cite{megalon,tigon,jain2024cxlsharing}, and current
prototypes, including ours, have none~\cite{cxlalloc}. Each host
caches pool lines privately, so after Node~A writes back an update,
Node~C keeps reading its stale copy, while Node~D sees the update
only because it invalidated first
(Figure~\ref{fig:cxl-non-coherent-pool}). Software must therefore
flush before it publishes, invalidate before it reads, and give
each region a single writer~\cite{hydrarpc,tigon,megalon,cxlalloc},
as our design does (\S\ref{sec:design}).

\subsection{Serverless Execution and Cold Starts}
\label{sec:background-serverless}

Each serverless function runs in a \emph{sandbox}, a
container or microVM with its own namespaces, cgroup, and root
filesystem~\cite{firecracker,sock}. A controller dispatches
requests to \emph{invokers}, OpenWhisk's per-host workers, each
managing the sandboxes on its host within a memory budget.
An \emph{instance} is a sandbox with an initialized function. In
OpenWhisk it serves one request at a time by default.

A request that finds an idle instance of its function gets a
\emph{warm start}. Otherwise the scheduler either queues it for a
busy instance, a \emph{delayed warm start}~\cite{cidre}, or
provisions a new instance. Provisioning from scratch, a
\emph{cold start}, creates the sandbox, starts the language
runtime, loads the code, and initializes the application, and it
dominates the response time of short
functions~\cite{sock,serverless}. Schedulers therefore keep idle
instances alive and pre-warm new ones. Both trade the memory that
idle instances hold for fewer cold starts
(\S\ref{sec:background-scaling}).

An instance's \emph{initialized state} is more than a process in
memory. It is the process together with the files that
initialization wrote, and neither is useful without the other.
Serverless systems build an instance in two steps: they start a
generic runtime first and initialize the function on top of it.
OpenWhisk delivers the function code to an already running
instance in a separate step before that instance serves any
request~\cite{openwhisk}, Azure Functions injects
code, dependencies, and configuration into pre-warmed runtime
instances~\cite{drops}, and AWS Lambda distinguishes runtime
initialization from function initialization in its execution
lifecycle~\cite{lambda_lifecycle}. This second step, which we call
\emph{initialization}, is where files appear. It unpacks the
deployed code and its dependencies, the language runtime writes
bytecode caches, and the application may generate indexes or
configuration files, all outside the runtime
image~\cite{openwhisk}. Later requests read these files
through ordinary file descriptors and memory mappings, and Lambda
SnapStart likewise saves disk state along with
memory~\cite{lambda_snapstart}.

\subsection{Snapshot Restore and Repurposing}
\label{sec:background-snapshot}
\begin{table}[t]
  \centering
  \small
  \setlength{\tabcolsep}{2.5pt}
  \renewcommand{\arraystretch}{1.15}
  \resizebox{\columnwidth}{!}{%
    \begin{tabular}{@{}lcccc@{}}
      \toprule
      & & \multicolumn{2}{c}{Provisioning} & \\
      \cmidrule(lr){3-4}
      System
        & \shortstack{Load\\balancing}
        & Restore
        & Repurposing
        & \shortstack{SLO-driven\\choice} \\
      \midrule
      OpenWhisk~\cite{openwhisk}
        & $\checkmark$ & $\times$ & $\times$ & $\times$ \\
      Flame~\cite{flame}
        & $\checkmark$ & $\times$ & $\times$ & $\times$ \\
      RainbowCake~\cite{rainbowcake}
        & $\triangle$ & $\times$ & $\triangle$ & $\times$ \\
      CiDRE~\cite{cidre}
        & $\triangle$ & $\times$ & $\times$ & $\times$ \\
      TrEnv~\cite{trenv}
        & $\triangle$ & $\checkmark$ & $\checkmark$ & $\times$ \\
      CXLfork~\cite{cxlfork}
        & $\triangle$ & $\checkmark$ & $\times$ & $\triangle$ \\
      \midrule
      \textbf{\name}
        & $\checkmark$ & $\checkmark$ & $\checkmark$ & $\checkmark$ \\
      \bottomrule
    \end{tabular}%
  }
  \caption{Scheduling decisions covered by prior systems.
    $\checkmark$ supported, $\triangle$ partial or
    implementation-dependent, $\times$ absent. CXLfork applies its SLO to
    page tiering, not to choosing a provisioning method.}
  \label{tab:system-comparison}
\end{table}

Two mechanisms make provisioning cheaper than a cold start.
\emph{Restore} skips initialization by recreating an instance from
a \emph{snapshot}, a saved copy of the function's memory pages, CPU
registers, and kernel state such as open files~\cite{criu,mitosis}.
Snapshots are taken right after
initialization~\cite{catalyzer,trenv,lambda_snapstart} or, in some
systems, after a few warm-up invocations~\cite{cxlfork}.
\emph{Repurposing} skips sandbox creation by reusing another
function's idle sandbox~\cite{pagurus,rainbowcake,trenv}, and
skips initialization as well when combined with a
snapshot~\cite{trenv}.

\textbf{Restore.}
Restore still creates a new sandbox for each
instance~\cite{catalyzer,reap}. Remote fork performs the restore on
another host, over RDMA~\cite{mitosis} or shared CXL
memory~\cite{cxlfork}. With the snapshot in a CXL pool, hosts map
its unchanged pages directly and keep writes private through
copy-on-write, so one snapshot backs instances on many
hosts~\cite{trenv,cxlfork}.

\textbf{Repurposing.}
Repurposing provisions an instance of function~$A$ inside an idle
instance of another function~$B$, which we call the \emph{donor}.
It cleans the donor, keeps its sandbox envelope
(namespaces and cgroup), and replaces its filesystem view with
$A$'s. Prior systems differ in what they do next. Pagurus
repurposes an idle instance as a zygote that carries packages
shared with similar functions, but still loads and initializes
$A$'s code~\cite{pagurus}. RainbowCake reuses a runtime-layer
container across functions of the same language, but still
initializes the user layer from scratch~\cite{rainbowcake}. TrEnv
makes sandboxes \emph{repurposable} across functions and restores
$A$'s memory from a pooled snapshot, so no initialization
runs~\cite{trenv}. Repurposing from a snapshot is the cheapest start
short of a warm one (\S\ref{sec:motivation}), but it spends another
function's state: $B$ loses an idle instance, and its next request
pays a start of its own. Because the donor has run another
function's code, the sandbox is cleaned before
reuse~\cite{trenv}, and our design takes donors only from the same
tenant (\S\ref{sec:design}).

\textbf{Files.}
Starting from a snapshot requires the files as well as the process.
A process restored on a host that lacks its initialized files
fails at the first access, and a host that has the files but not
the process still has to initialize. Process-level snapshot
systems capture memory carefully but assume the files are already at the
destination: CRIU reopens them by path~\cite{criu}, TrEnv supplies
them through a function-specific overlay~\cite{trenv}, and CXLfork
assumes an identical root filesystem on every
host~\cite{cxlfork}. These assumptions hold on the host that ran
initialization and nowhere else.

\subsection{Serverless Scheduling Policies}
\label{sec:background-scaling}

A serverless scheduler makes four decisions: which idle instances
to keep, where to run a request, whether a request should wait for
a busy instance, and how to provision an instance when it does not
wait. Cluster managers split these across an autoscaler, a placer, and a
load balancer with a request queue~\cite{dirigent}, and prior
policies each target a subset of them
(Table~\ref{tab:system-comparison}).

\textbf{What to keep.}
Keep-alive and pre-warming policies decide how long idle instances
stay and when new ones are prepared. Serverless in the Wild sizes
both windows from each function's invocation
history~\cite{serverless,drops}, FaasCache treats keep-alive as
caching~\cite{faascache}, RainbowCake keeps and pre-warms each
layer separately~\cite{rainbowcake}, FLAME reclaims redundant
instances through a central controller~\cite{flame}, and Medes
deduplicates idle sandboxes to keep more of them~\cite{medes}. All
of them trade idle memory against cold starts. None considers that
a pooled snapshot makes a released instance cheap to bring back.

\textbf{Where to run.}
Placement trades locality against load balance: sending a
function's requests to the invokers that hold its warm instances
finds more warm starts but concentrates load, while spreading them
balances load at the cost of more cold starts~\cite{hermod}. OpenWhisk favors warm starts: it hashes each
function's namespace and name to a home invoker and overflows to
others only when it saturates, so a popular function, or several
functions hashed to the same invoker, fills
it~\cite{openwhisk}. This trade-off exists
because initialized state is bound to the invoker that created it.

\textbf{Whether to wait.}
When all instances of a function are busy, a delayed warm start may
or may not beat a cold start. CiDRE provisions speculatively while
watching busy instances and serves the request with whichever is
ready first~\cite{cidre}, and Hermod holds requests at the
controller until an invoker can run them immediately~\cite{hermod}.
Deadline-aware schedulers order queued requests by priority or
remaining slack~\cite{sequoia,atoll,fifer} and provision
instances ahead of predicted load~\cite{fifer,kraken}. None of them
can start an instance from a snapshot, so a request that does not
wait always pays a cold start, and CiDRE makes this choice without
regard to the request's SLO.

\textbf{How to provision.}
Restore and repurposing (\S\ref{sec:background-snapshot}) add two
provisioning methods between warm and cold starts, but the systems
that introduce them stop at the mechanism. Pagurus and TrEnv do not
choose among repurposing, restore, and
waiting~\cite{pagurus,trenv}. CXLfork applies its SLO to page
tiering and keep-alive of restored instances, after restore has
been chosen~\cite{cxlfork}. No prior policy chooses among these
methods per function against its SLO, decides on which invoker to
apply them, or decides which functions should keep warm instances
instead.

\section{Motivation}
\label{sec:motivation}

A scheduler can skip initialization only by sending a request to an
idle instance of its function, because a function's initialized
state lives only in its instances, each bound to the invoker that
created it (\S\ref{sec:background-scaling}). This binding fixes a
trade-off between locality and load balance, which better
keep-alive, placement, and queueing policies can tune but not
escape (Table~\ref{tab:system-comparison}). Pooled snapshots in CXL
memory break the binding: once initialized state lives in the pool,
any invoker can restore the function, so placement no longer has to
follow warm instances~\cite{trenv,cxlfork}. Two problems remain
before a scheduler can exploit this. Existing pooled snapshots are
not yet usable across non-coherent hosts and leave the files that
initialization wrote behind, and an instance started from a snapshot behaves differently for each
function, so which
provisioning method a request takes, and which instances are kept,
must be decided per function.

\subsection{The Locality--Balance Trade-off}
\label{sec:motivation-tradeoff}

\begin{figure}[t]
  \centering
  \includegraphics[width=\linewidth]{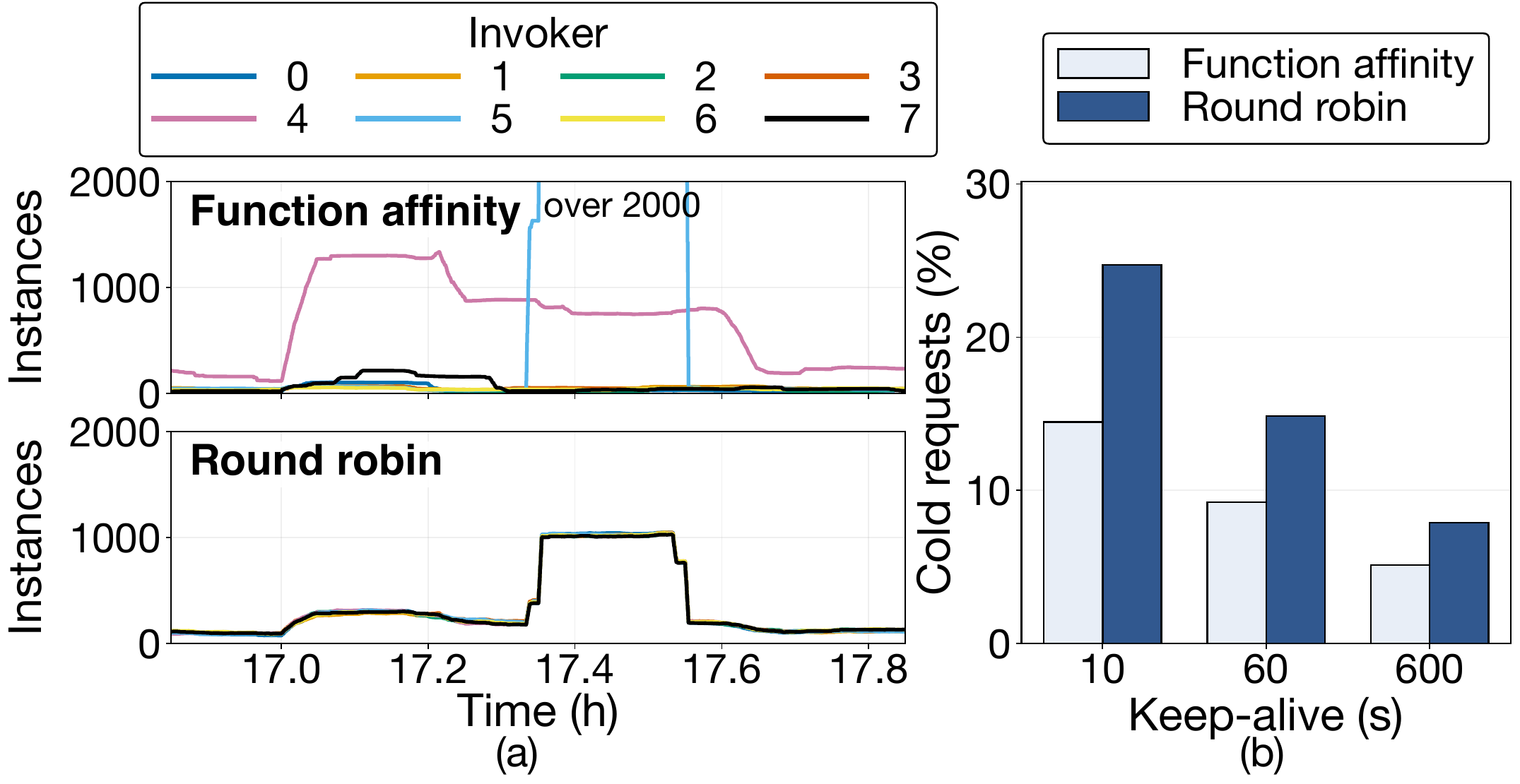}
  \caption{Affinity versus round-robin placement in an idealized
    trace replay. (a) Per-invoker instance counts during a burst
    under each placement, above the request rate. (b) Cold-request rate by keep-alive time.}
  \label{fig:motivation-placement-tradeoff}
\end{figure}

When warm instances are the only reusable state, a scheduler cannot
have both locality and load balance. A warm instance keeps its
initialized state in its invoker's local memory, where no other
invoker can use it, so a request gets a warm start only if it is
sent to an invoker that holds an idle instance of its function.
Under a burst, this concentrates the function's requests on those
few invokers, where requests queue and other functions' instances
are evicted while other invokers sit idle. Spreading the requests for balance sends them to
invokers without a warm instance, where they cold-start.

\begin{figure}[t]
  \centering
  \includegraphics[width=\linewidth]{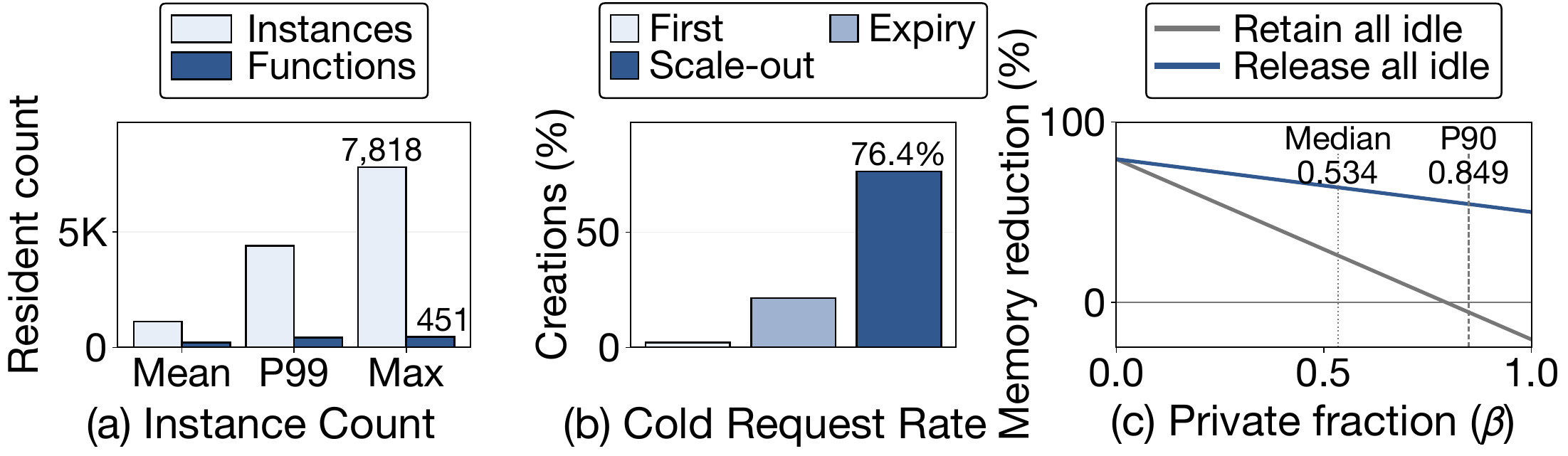}
  \caption{Idealized trace replay of 2,048 functions under function affinity.
(a) Resident instances and distinct resident functions.
(b) Instance creations by cause.
(c) Estimated memory reduction relative to cold-started instances.}
  \label{fig:motivation-sharing-opportunity}
\end{figure}

We replay 2,048 bursty Azure functions~\cite{serverless} on eight
invokers under the two extremes, function affinity for locality and
round robin for balance, keeping idle instances for 600 seconds and
ignoring capacity limits and creation delay. As
Figure~\ref{fig:motivation-placement-tradeoff} shows, affinity finds
warm instances but piles 6,756 instances on one invoker during a
burst, whereas round robin places about 1,040 on each and raises the
cold-request rate from 5.14\% to 7.89\%. Longer keep-alive narrows
this gap only by holding more idle memory. Both rates are low because
the replay never evicts: with real capacity limits, one invoker could
not hold 6,756 instances and would evict or overflow, so the
trade-off is only sharper in practice. Either way, the cluster
keeps many copies of the same state: even under affinity, resident
instances peak at 7,818 for only 451 distinct functions
(Figure~\ref{fig:motivation-sharing-opportunity}(a)), and 76.4\% of
instance creations are scale-outs, created while other instances of
the same function are running
(Figure~\ref{fig:motivation-sharing-opportunity}(b)).

Better placement can only choose a point between these extremes,
because both are defined by where warm instances sit. Either end
slows requests and rebuilds state that the cluster already holds.

\observation{Locality packs a function's requests onto the few
invokers that hold its warm instances, where they queue and evict
other functions' instances. Balance spreads them to invokers without
one, where they cold-start. Either way requests slow down.}

\subsection{Pooled Snapshots Break the Trade-off}
\label{sec:motivation-opportunity}

A pooled snapshot breaks this trade-off: once a function's
initialized state lives in the pool, any invoker can start the
function without a cold start, so placement no longer has to follow
warm instances. Any host that maps the pool can restore the function
into a new sandbox or into another function's idle sandbox, keeping
writes private through copy-on-write~\cite{trenv,cxlfork}. A request
can then go to the least loaded invoker and pay a restore instead of
a cold start. We call an instance started this way, by restore or
repurposing, \emph{snapshot-backed}: its unmodified pages stay in
the pool, and it needs local DRAM only for its private state, the
pages it modified through copy-on-write and the memory it allocated.
We write $\beta$ for this private share of its resident memory:
$\beta=0$ means it runs entirely from the snapshot, and $\beta=1$
means it holds its whole footprint in local DRAM, as a cold-started
instance does. An idle snapshot-backed instance also no longer has to
be kept to avoid a cold start later: it can be released and restored
on demand.

\begin{figure}[t]
  \centering  \includegraphics[width=0.75\linewidth]{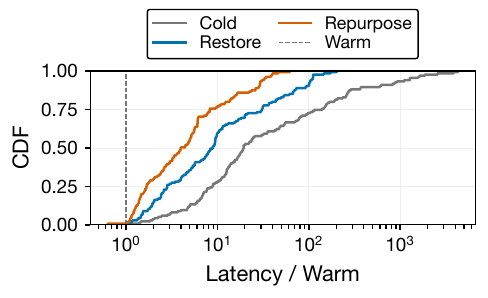}
  \caption{First-response latency of Cold, Restore, and
    Repurpose, normalized to each function's Warm median. CDF
    over 135 functions on our testbed. Restore and Repurpose
    serve initialized files from the pool
    (\S\ref{sec:fs-template}).}
  \label{fig:motivation-third-state}
\end{figure}

We measure first-response latency on our testbed for 135 benchmark
functions, drawn from 27 families in the RainbowCake, TrEnv, and
CiDRE suites and run with five inputs each across Python, Node.js,
and Java (\S\ref{sec:eval-methodology}). Initialized files are
served from the pool (\S\ref{sec:fs-template}).
Normalized to each function's Warm median, the medians are
19.34$\times$ for Cold, 8.92$\times$ for Restore into a new sandbox,
and 3.99$\times$ for Repurpose into another function's idle sandbox
(Figure~\ref{fig:motivation-third-state}), and the ordering holds
per function: Restore beats Cold for all 135 functions, and
Repurpose beats Restore for 134.

On the replay of \S\ref{sec:motivation-tradeoff},
Figure~\ref{fig:motivation-sharing-opportunity}(c) estimates how
much memory a pooled snapshot would save, averaged over time. The
baseline is the replay's cold-started instances, running and idle,
each holding its whole footprint with a pool, the estimate counts
one snapshot per resident function plus each instance's private
share $\beta$. We consider two ways
to use the snapshot. \emph{Retain} keeps every idle instance, as
today, but makes it snapshot-backed, so it holds only its private
share $\beta$ of the footprint.
\emph{Release} drops an instance as soon as it is idle and restores
it from the snapshot when the next request arrives, so only busy
instances hold memory. With the median $\beta$ of 0.53 that we
measure in \S\ref{sec:motivation-scaling}, Retain saves about 26\%
and Release about 64\%. With the P90 $\beta$ of 0.85, snapshot-backed
instances are mostly private, so the snapshots, about 21\% of the
baseline, cost more than shrinking the instances saves: Retain uses
about 5\% more memory than the baseline, while Release still saves
about 55\% because the idle instances it drops are gone entirely.

Locality and balance thus stop competing. A request can go to the
least loaded invoker and pay under half a cold start, or less by
reusing another function's idle sandbox, and idle instances can be
released instead of kept against the next burst, which is where most
of the memory saving comes from. The rest of this section asks what
this depends on.

\observation{A pooled snapshot breaks the locality--balance
trade-off: any invoker can start a function at under half the
latency of a cold start, and idle instances can be released instead
of kept, which saves most of the memory.}

\subsection{Pooled Memory Alone Is Not Enough}
\label{sec:motivation-filesystem}

The pooled snapshots that make this possible are not yet usable
across hosts. A host that restores a function must see a complete,
unchanging snapshot in a pool without coherence, and it must have
the files that initialization wrote.

Without coherence, the host that creates a snapshot may still hold
part of it in its own cache when another host reads it, and a host
that has read a snapshot may keep stale cache lines after it changes
(Figure~\ref{fig:cxl-non-coherent-pool}). Sharing a snapshot safely
therefore needs a protocol: the creating host must write the snapshot
back to the pool before others use it, other hosts must drop their
cached copies before first reading it, the snapshot must never change
while any host uses it, and new snapshots must go to separate regions
so that creating one does not disturb restores from another. Prior
shared-CXL systems follow a similar rule, giving each shared region a
single writer~\cite{hydrarpc,tigon,cxlalloc}, but TrEnv and CXLfork
were evaluated on a single machine, where the pool stays coherent,
and do not provide it~\cite{trenv,cxlfork}.

Existing pooled snapshots also share process memory but not the
files, and a network filesystem does not close this gap.
Initialization writes code,
dependencies, caches, and generated files outside the runtime image,
and the restored process reads them through ordinary file
descriptors and mappings (\S\ref{sec:background-serverless}).
TrEnv and CXLfork share process memory through the pool but assume
these files are already at the destination, which holds only on the
host that ran initialization (\S\ref{sec:background-snapshot}). A
network filesystem can supply them, but data not yet in the
destination's page cache must cross the network before the first
response, and cached data is duplicated in the page cache of every
host that uses it.

\begin{figure}[t]
  \centering
  \includegraphics[width=\linewidth]{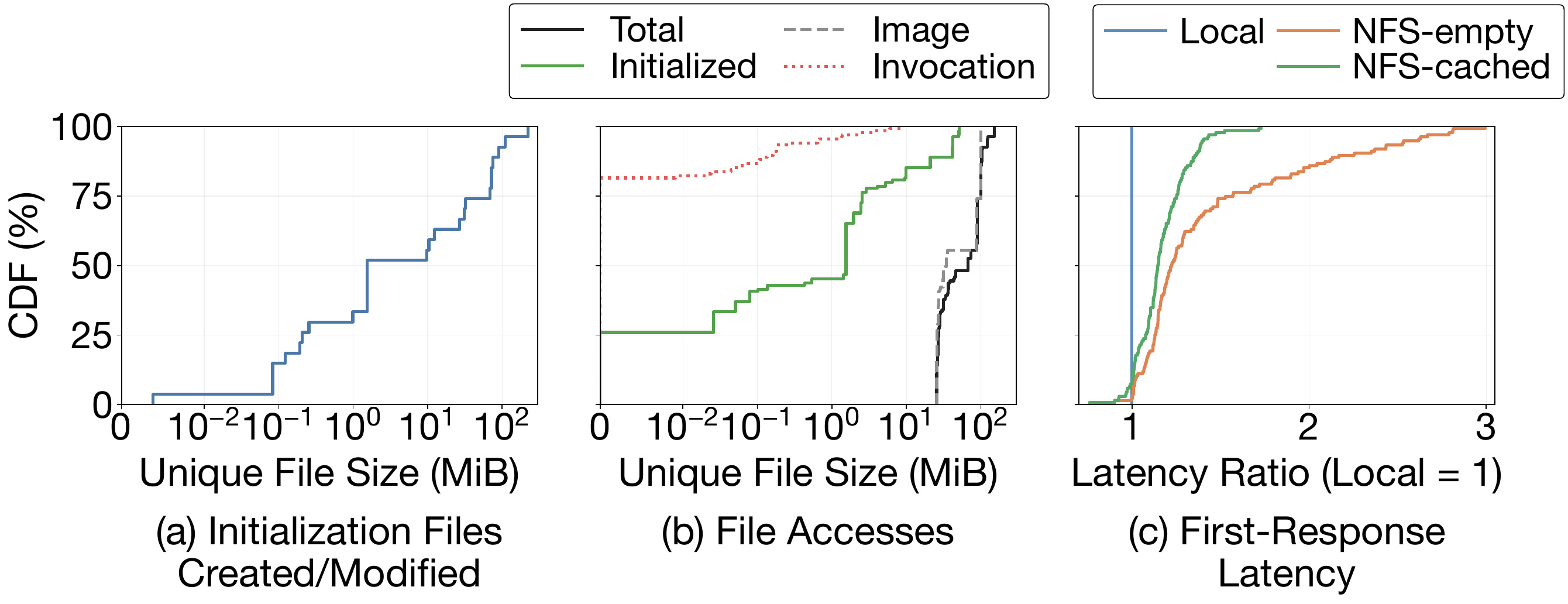}
  \caption{135 functions. (a) Files created or modified during
    initialization. (b) Files read over five invocations, by
    origin. (c) Latency from filesystem preparation through the
    first response, normalized to Local.}
  \label{fig:motivation-files}
\end{figure}

We record file activity for the 135 functions over initialization
and five later invocations, counting each file's logical size once.
Initialization creates or modifies files outside the runtime image
in every function, 1.55\,MiB at the median and up to 221\,MiB
(Figure~\ref{fig:motivation-files}(a)), and in 100 of the 135
functions, spanning 20 of the 27 families, later invocations read up
to 51\,MiB of them (Figure~\ref{fig:motivation-files}(b)). We then
restore the same snapshot from CXL and run one invocation with the
files served three ways: from the destination's NVMe
(\emph{Local}), over NFS from another machine with an empty page
cache (\emph{NFS-empty}), and over NFS after a prior invocation has
filled the page cache (\emph{NFS-cached}). Measured from filesystem
preparation through the first response, as the median of three
trials, and normalized to Local
(Figure~\ref{fig:motivation-files}(c)), NFS-empty takes
1.22$\times$ for the median function and 2.22$\times$ at the P90, and NFS-cached
still takes 1.15$\times$ and 1.36$\times$: a populated page cache
removes the network transfer but not the remote file access, which
still adds 15\% for the median function and 36\% at the P90.

Placing process memory in the pool thus solves only part of a
restore on another host: the snapshot must be shared safely, and
the files must travel with it. For three quarters of the functions, the
restored process accesses these files, so it needs them at the
destination, and a network filesystem supplies them only at an
extra cost on every first response. The latency
of Figure~\ref{fig:motivation-third-state} holds only if the files
are shared as cheaply as process memory, and the same applies to
repurposing, since the target function needs its own
files~\cite{trenv}. Section~\ref{sec:fs-template} shares them
through the pool alongside the snapshot.

\observation{A restore on another host needs more than pooled
memory: the snapshot must be shared safely without coherence,
and the files that initialization wrote must be shared too, since a
network filesystem leaves file preparation on the critical path even
when the page cache is populated.}

\subsection{Snapshots Behave Differently per Function}
\label{sec:motivation-scaling}

\begin{figure}[t]
  \centering
  \includegraphics[width=\linewidth]{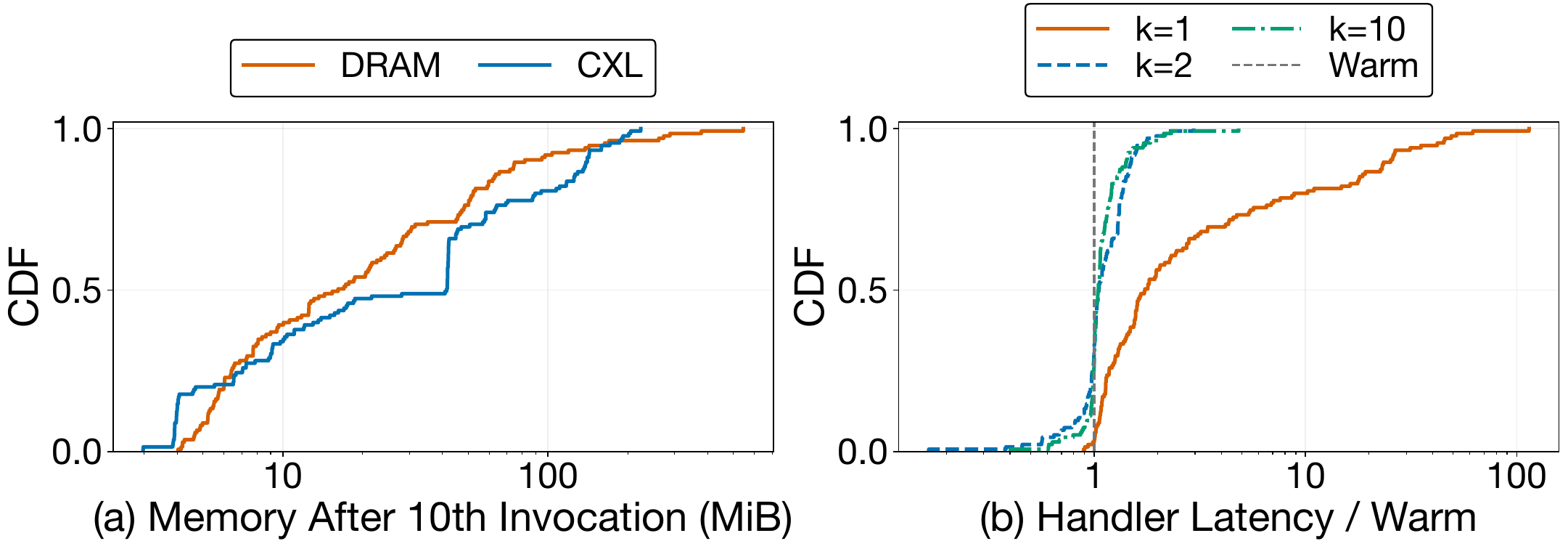}
  \caption{After one repurposing, 135 functions. (a) DRAM- and
    CXL-backed resident mappings after ten invocations.
    (b) Handler latency normalized to Warm at invocation
    $k = 1, 2, 10$.}
  \label{fig:motivation-scaling}
\end{figure}

Even with files in the pool, a snapshot-backed instance behaves
differently for each function: functions differ widely in the DRAM
such an instance comes to hold
and in how much its first execution slows down, so a scheduler must weigh each function's characteristics when
it chooses a provisioning method and decides what to keep. A shared snapshot
does not bound a snapshot-backed instance's local memory, because writes create
private copies through copy-on-write and new allocations add DRAM
regardless of the snapshot. Execution also starts slower than on a
long-running warm instance, whose pages already sit in local DRAM
and whose runtime and caches are already warm. How much of either a
function incurs depends on what it does after it starts.

We repurpose each of the 135 functions once and run ten
invocations. A restore starts the process the same way, from pages
in CXL, and differs only in creating a new sandbox
(\S\ref{sec:fs-template}). Memory varies
the most. After ten invocations, a snapshot-backed instance holds 4.03 to
544.80\,MiB in DRAM, a spread of more than 100$\times$, and its
private share $\beta$ ranges from 0.03 to 0.99, with a median of
0.53 and a P90 of 0.85 (Figure~\ref{fig:motivation-scaling}(a)).
Some functions thus keep almost all their memory in the shared
snapshot and are cheap to keep, while others hold nearly all of it
in DRAM.
Execution varies less but still matters. Handler latency, excluding
the repurposing itself and normalized to Warm at the same invocation
index, has a median of 1.74$\times$ on the first invocation and
1.05$\times$ by the second and tenth
(Figure~\ref{fig:motivation-scaling}(b)). A freshly restored or repurposed
instance therefore pays a one-time penalty on its first request,
which a tight SLO may not absorb, while a snapshot-backed instance
that has already run is nearly as fast as a warm one. Some functions stay slower even at the tenth
invocation, 28 of 135 above 1.2$\times$ and 10 above 1.5$\times$, so
for them the penalty never fully disappears.

Both properties differ by function. Keeping an idle snapshot-backed
instance costs little DRAM for some functions and nearly its whole
footprint for others, and giving it up costs the next request a first-execution
penalty that only some SLOs can absorb. Whether a function can give
up its instances therefore depends on its SLO. With a loose SLO, a restore fits, and its idle instances
can be released or lent as donors. With a tighter one, only
repurposing fits, so it needs a donor. With the tightest, only warm
reuse fits, and its instances must be protected. A policy that
treats all functions alike either wastes the memory that snapshots
save or misses the SLOs that warm instances would have met, so
Section~\ref{sec:routing} makes this choice per function.

\observation{A snapshot-backed instance can come to hold nearly its
full footprint in DRAM and runs slower on its first request, by
amounts that differ per function. Choosing each request's
provisioning method, and which instances to keep, is therefore a
scheduling problem that must be solved per function against its
SLO.}

\section{Design}
\label{sec:design}

\subsection{Overview}
\label{sec:design-overview}

\begin{figure}[t]
    \centering    \includegraphics[width=\linewidth]{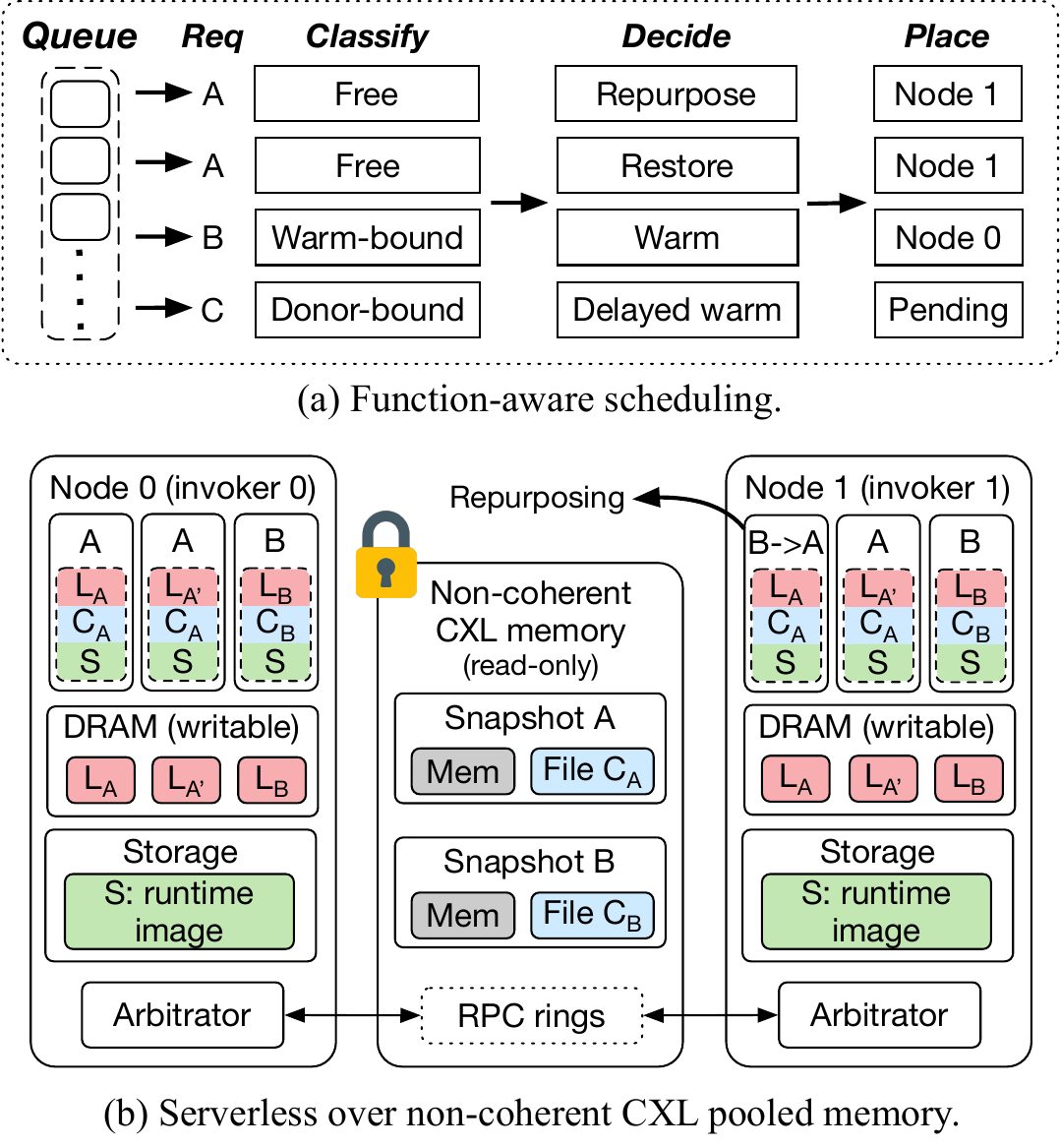}
    \caption{System overview. (a) SLO-driven request scheduling. (b) Snapshots shared read-only in the CXL pool, with private writes in local DRAM.}
    \label{fig:overview}
\end{figure}

We design a serverless system that shares each function's initialized state through CXL pooled memory and provisions each request from it according to the function's SLO (Figure~\ref{fig:overview}).
\name addresses three challenges. First, the pool has no cross-host
coherence (\S\ref{sec:motivation-filesystem}). A per-host \emph{CXL
arbitrator} publishes each snapshot once, from a single writer, as
immutable (\S\ref{sec:design-coordination}). Second, existing pooled
snapshots leave files behind (\S\ref{sec:motivation-filesystem}).
\emph{FS-template} places the initialized files in the pool beside
the process snapshot (\S\ref{sec:fs-template}). Third, instances
started from a snapshot behave differently for each function
(\S\ref{sec:motivation-scaling}). A function-aware scheduler picks
each request's provisioning method, and which instances to keep,
against the function's SLO (\S\ref{sec:routing}).

\subsection{Snapshot Coordination}
\label{sec:design-coordination}

\name does not introduce a new coherence protocol. It observes
that a function snapshot has a lifecycle that fits the
single-writer discipline prior shared-CXL systems already
use~\cite{hydrarpc,tigon,cxlalloc}: it is built by one host,
published once, and then only read. It applies that
discipline to snapshot publication, extends it unchanged to
files in \S\ref{sec:fs-template}, and runs it on a real pool
without hardware coherence. The rule is that a snapshot is built
under \emph{exclusive ownership}, published once as
\emph{immutable}, and then reused \emph{read-only} by any host,
while every later change stays private to one instance. Without
it, a reader could observe a partially written or stale
snapshot.

The first host to initialize a function acts as its builder: it
runs the function's initialization once, captures the result,
and publishes it, so every later instance on any host is restored from
the snapshot instead of initializing again. A \emph{CXL arbitrator} on each host enforces the
rule by mediating allocation, publication, and lookup. One
designated arbitrator grants builders exclusive ownership of
disjoint pool regions and holds the publication registry. A
builder flushes its completed snapshot to the pool before
registering it, and a reader invalidates its stale cache lines
before first access. Published contents never change, and a new
capture receives a new identity, so a reader never re-validates
what it has mapped. Arbitrators talk through HydraRPC-style
request and response rings~\cite{hydrarpc}, in which each shared
cache line has a fixed writer and visibility is made explicit,
so coordination itself needs no coherence and stays off the
path of ordinary snapshot reads. Hosts restore published
snapshots while others build new ones in separate regions.

\subsection{FS-template}
\label{sec:fs-template}

FS-template makes a function's initialized files part of its
snapshot, so that a destination maps them from the pool
instead of staging a file tree. A restored process needs the
files that deployment and initialization produced
(\S\ref{sec:motivation-filesystem}), and FS-template supplies
them as an immutable filesystem snapshot, paired with the
process snapshot and shared under the rule of
\S\ref{sec:design-coordination}. Combined with TrEnv's process
restore and repurposing~\cite{trenv}, a destination
provisions an instance without copying any initialized file.

\noindent\textbf{Three layers.}
We build FS-template on
DAXFS~\cite{daxfs}, a filesystem that accesses memory-backed
file data directly and copies up at page granularity, and
organize files into three layers in the manner of OverlayFS.
\emph{S} (storage) holds the immutable runtime image on each
host's local storage. \emph{C} (CXL) holds the file contents
and filesystem metadata created or modified during deployment
and initialization. \emph{L} (local DRAM) holds each instance's
subsequent changes. S and a sealed C form the FS-template. L
makes an instance writable. The filesystem presents the three
as one directory tree, with higher layers overriding lower
ones, $L \rightarrow C \rightarrow S$. For a Python function,
the interpreter and standard library live in S, the deployed
handler, unpacked dependencies, and an index file generated
during initialization live in C, and after a restore the
request output and any modified pages of the index live in
that instance's L. Other instances keep seeing the original
index in C. Reads of C-backed data go to the shared pool
directly. A write copies only the affected pages into L, and
renames and attribute changes stay in L as well, so neither
the template nor other instances change.

\noindent\textbf{Sealing.}
The template is built in place rather than copied into the
pool afterwards. During initialization the builder mounts C as
the function's writable layer, so every file that initialization
creates or modifies, from unpacked dependencies to generated
indexes, is written directly into CXL memory. When
initialization completes, C already holds the initialized file
state at the location other hosts will read. The builder then
pauses the function and \emph{seals} C. Sealing moves no data.
It marks C read-only in the pool and rejects any later change to
file data or metadata. The order matters. CRIU~\cite{criu},
the userspace checkpoint/restore tool on which TrEnv's process
snapshots are built, captures the process only after C is
sealed, so every file mapping in the
process snapshot refers to a file version that can no longer
change, and the arbitrator registers the process snapshot and
the filesystem descriptor of C under one snapshot identity. From
this point C is published like any other snapshot: flushed by
the builder, invalidated by readers on first access, and never
modified again. Instances write only into their own L. The
template therefore stays consistent across hosts with no further
invalidation or write coordination, because there is nothing
left to coordinate.

\noindent\textbf{Restoring through the template.}
A restore maps the two halves of a snapshot in order and
then resumes the process. The destination first looks up the
snapshot identity at the arbitrator, maps C from the pool, and
mounts $L \rightarrow C \rightarrow S$ with a fresh, empty L.
The initialized files are now visible at their original paths
before any process exists. It then maps the process memory:
TrEnv's mm-template maps the snapshot's pages from the pool into
the new process with copy-on-write isolation, so unchanged pages
are read from CXL and modified pages become private. Finally a
modified CRIU restores the remaining process state. The
modification is small but essential: CRIU reopens the process's
file mappings through the read-only template rather than by
path, which keeps them bound to the exact file version the
snapshot was captured against. Repurposing follows the same
steps on an existing sandbox. For the $B \rightarrow A$ case in
Figure~\ref{fig:overview}, \name swaps B's filesystem view
for A's template and a fresh L, maps A's memory, and
restores A's process. The sandbox envelope, its namespaces and
cgroup, stays in place, while the filesystem root is replaced
entirely, including the runtime base S when A and B use
different runtimes. Neither method copies A's
initialized files to the destination.

\subsection{Function-Aware Scheduling}
\label{sec:routing}

The scheduler keeps as few idle instances as possible while every
function still meets its SLO. It treats the time a function's SLO
allows as slack and spends it on the cheapest provisioning method that fits, protecting
warm capacity only for functions that no snapshot method can serve
in time. It answers three questions.
\begin{list}{\textbullet}{\setlength{\leftmargin}{1.2em}%
  \setlength{\itemsep}{2pt}\setlength{\topsep}{3pt}%
  \setlength{\parsep}{0pt}}
  \item \textbf{\emph{What can this function afford?}}
    Which provisioning methods fit its SLO. Decided per function.
  \item \textbf{\emph{Where does this request go, now or later?}}
    Decided per request, on any \emph{invoker}, the per-host
    worker with its own cores, DRAM, and sandboxes, not only
    where a warm instance sits.
  \item \textbf{\emph{What does the cluster keep?}}
    Which idle instances stay and which are given up.
\end{list}

\begin{figure}[t]
  \centering
  \includegraphics[width=\linewidth]{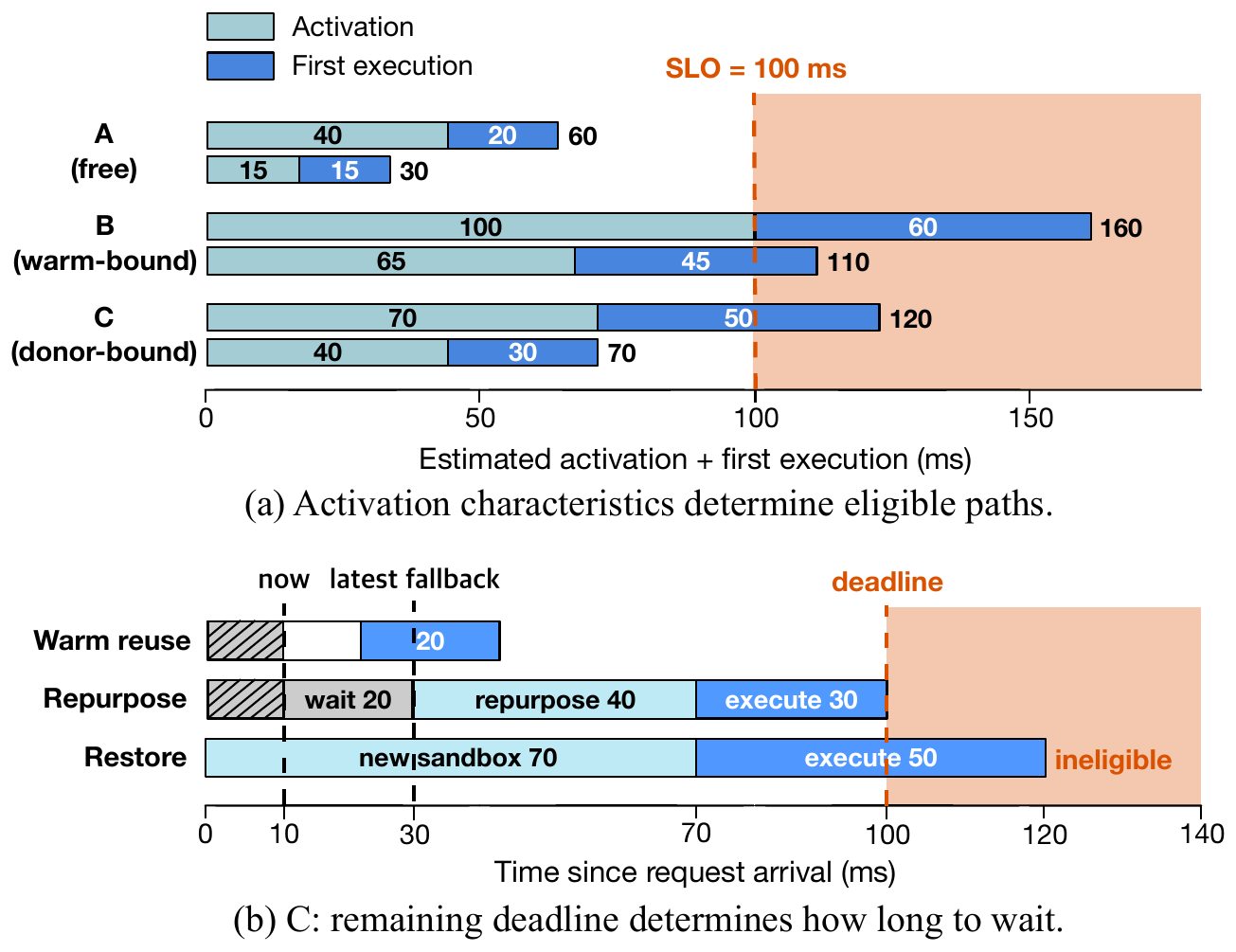}
  \caption{Illustrative scheduling decisions. (a) Classification
  by provisioning-plus-first-execution cost (rep: repurposing).
  (b) C's remaining slack under reclamation pressure,
  assuming a warm-wait estimate fits the slack.}
  \label{fig:function-aware-example}
\end{figure}

\noindent\textbf{Classifying functions by what they can afford.}
Each function $f$ has an SLO $D_f$, the response time it must
meet from arrival to first response. For provisioning method
$p\in\{\mathrm{restore},\mathrm{rep}\}$, where restore builds a
fresh sandbox and rep repurposes an idle one left by another
function, let $\widehat{C}_{f,p}$ estimate the time from
provisioning through the end of the first execution. The first
execution is included because it, not the provisioning alone,
carries the slowdown of running from a snapshot
(\S\ref{sec:motivation-scaling}). The slack a method leaves is
\begin{equation}
b_{f,p}=D_f-\widehat{C}_{f,p},
\label{eq:slack}
\end{equation}
and a method with positive slack meets the SLO with time to
spare. The most permissive method that does so gives the class:
\begin{equation}
\mathcal{C}_f=
\begin{cases}
\text{Free}, & b_{f,\mathrm{restore}}>0,\\
\text{Donor-bound}, & b_{f,\mathrm{rep}}>0,\\
\text{Warm-bound}, & \text{both methods measured},\\
\text{Unknown}, & \text{otherwise}.
\end{cases}
\label{eq:function-class}
\end{equation}
A Free function can be restored anywhere. A Donor-bound function
meets its SLO only by repurposing, so it needs a \emph{donor},
an idle instance of another function in the same tenant that
is not protected. A Warm-bound function meets it with neither method
and relies on warm capacity. An Unknown function has an
unmeasured method, so one request is let through as a
\emph{probe}, served normally, while the rest wait for its
measurement. Estimates are medians over a sliding 10-minute
window, refreshed every second, with first and subsequent
executions tracked separately. Classes tighten immediately but
relax only after 10~seconds of supporting samples, so a single
fast sample cannot move a function onto a method it cannot
sustain.

\noindent\textbf{Routing a request.}
The class fixes which methods a request may take. Routing decides
where, and whether now or after a wait
(Algorithm~\ref{alg:function-aware}). It tries five steps, and
the first that applies decides.
\textbf{Warm start}: an idle warm instance of the function
serves the request.
\textbf{Cold start}: a function with no published snapshot
builds an instance from scratch.
\textbf{Warm-bound waits}: neither snapshot method meets its SLO,
so the request waits for a warm instance.
\textbf{Snapshot provisioning}: each invoker offers at most one
candidate, repurposing if it holds a donor and a restore
otherwise, the latter only to a Free function. If any candidate
has free memory, the request is reserved on the least loaded of
them immediately.
\textbf{Wait or evict}: if every candidate would have to evict
an idle instance, the request waits when a warm instance is
forecast to return within its remaining slack, and otherwise
evicts the least valuable idle instance on the best candidate.
Placement thus follows what each invoker currently holds rather
than where the function last ran, which relaxes the trade-off of
\S\ref{sec:motivation-tradeoff}.

\noindent\textbf{Waiting or evicting.}
Provisioning where no memory is free evicts an idle instance that
another request might reuse, so the order follows one principle:
spend the request's own slack before anyone else's state.
Provisioning on free memory is taken at once, since it costs no one
anything and the class guarantees the SLO. When provisioning would
evict, the scheduler instead waits if a busy instance of the function
is forecast, from its in-flight and queued requests, to return within
the request's remaining slack
$w_{r,p}(t)=\max\{0,\,b_{f,p}-(t-a_r)\}$, where $a_r$ is its arrival
time. Otherwise it evicts the least valuable idle instance:
unprotected before protected, then from Free to Warm-bound, then
least recently used. Waiting requests are reconsidered whenever a
warm instance returns, capacity changes, or an estimate is updated.

\begin{algorithm}[t]
\caption{Function-aware scheduling}
\label{alg:function-aware}
\small
\begin{algorithmic}[1]
\Procedure{Schedule}{$r,t$}
  \State $f\gets\Call{Function}{r}$
  \State \textbf{if} idle warm $f$ \textbf{then return} \Call{WarmStart}{$r$}
  \State \textbf{if} snapshot absent \textbf{then return} \Call{ColdStart}{$r$}
  \State \textbf{if} $\mathcal{C}_f=\text{Warm-bound}$ \textbf{then return} \Call{Pend}{$r$}
  \State \textbf{if} $\mathcal{C}_f=\text{Unknown}$ and probe outstanding \textbf{then return} \Call{Pend}{$r$}
  \State $P\gets\Call{Candidates}{f,\mathcal{C}_f}$ \Comment{one per invoker}
  \State sort $P$ by (needs eviction, protected loss, load)
  \State \textbf{if} $P=\emptyset$ \textbf{then return} \Call{Pend}{$r$}
  \State $(h,p)\gets$ head of $P$
  \If{$(h,p)$ needs no eviction}
    \State \Return \Call{Reserve}{$r,h,p$}
  \EndIf
  \State $w\gets\max\{0,b_{f,p}(t)-(t-a_r)\}$
  \State $q\gets$ forecast warm wait, or unknown
  \If{$w>0$ and $q$ known and $q\leq w$}
    \State \Return \Call{Wait}{$r,a_r+b_{f,p}(t)$}
  \EndIf
  \State \Return \Call{ReserveWithEviction}{$r,h,p$}
\EndProcedure
\end{algorithmic}
\end{algorithm}

\noindent\textbf{Retaining capacity per function.}
An idle instance is worth keeping only if its function cannot
afford to lose it, and the class says which functions those are.
Warm-bound functions get a \emph{warm target}, the number of
instances recent arrivals require, raised immediately and
lowered gradually so that an ending burst does not release its
capacity at once. The target drops by one every 10~seconds, never
below current demand, and an instance above it that has been idle
for 10~seconds is retired. Instances up to the target are protected: no
request may repurpose them, and they are evicted only when no
invoker can make room otherwise. Every other idle instance stays
warm for its own function until another request needs a donor
or memory, and is then taken, Free first, then Donor-bound, then
unprotected Warm-bound. This is the Retain-or-Release decision
of \S\ref{sec:motivation-opportunity} made per function:
capacity is held where a restore would miss the SLO and
released everywhere else. When a non-Free function has pending
demand below its target, an instance is prepared for it in the
background, throttled for Warm-bound functions as in
CiDRE~\cite{cidre}. Reservations are made centrally and
validated by the invoker, so two requests never claim the same
memory or donor.

\section{Evaluation}
\label{sec:eval}
 
Our evaluation asks three questions: does \name keep fewer instances and less local memory than existing policies without giving up SLOs, does FS-template help beyond a populated file cache, and which scheduling decisions explain the result? We answer all three on
the CXL testbed. A simulator then carries the comparison beyond the
testbed, to larger clusters and a tighter SLO, and we read its
results as relative comparisons only.

\begin{figure*}[!ht]
  \centering
  \includegraphics[width=\textwidth]{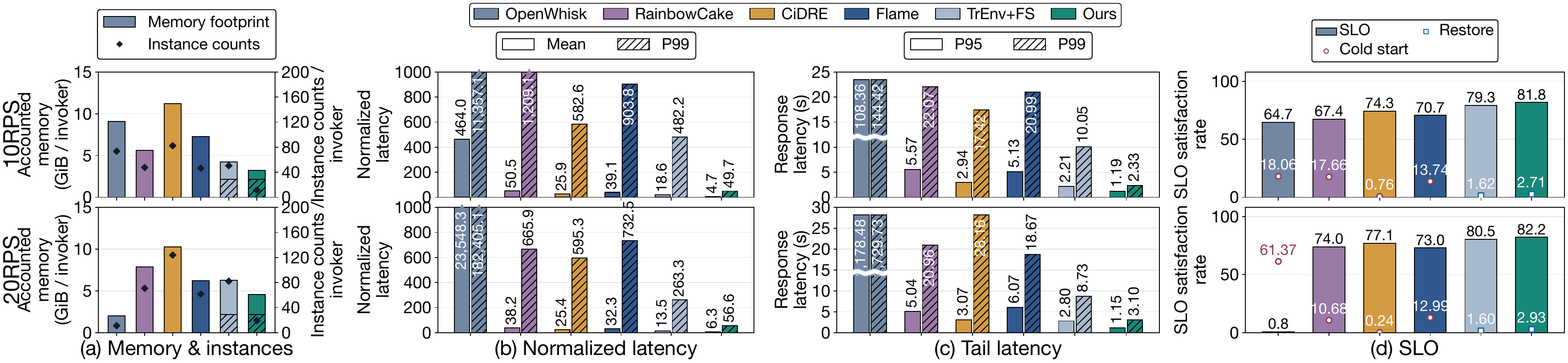}
  \caption{Results at 10 (top) and 20 requests/s (bottom):
  (a) memory footprint, including pooled snapshots, and instance
  count per invoker (b) normalized mean and P99 latency
  (c) request-weighted P95 and P99 latency (d) SLO satisfaction
  rate with cold-start (circles) and restore (squares) rates.
}
\label{fig:eval-system}
\end{figure*}
 
\subsection{Methodology}
\label{sec:eval-methodology}
 
\noindent\textbf{Testbed.}
The \name prototype, built on OpenWhisk, runs on two machines attached to SK hynix's NIAGARA CXL pooled-memory platform, each with two 32-core Intel Xeon Gold 6548Y+ processors.
Because the
pool connects only two machines, we emulate eight hosts by running
four invokers per machine, each with eight physical cores and a
32\,GiB budget. Snapshots and sealed C layers reside in the CXL
pool, and private L layers in local DRAM.
 
\noindent\textbf{Systems compared.}
We compare \name with an unmodified OpenWhisk and with
RainbowCake~\cite{rainbowcake}, CiDRE~\cite{cidre},
Flame~\cite{flame}, and TrEnv~\cite{trenv}, implemented as policies
on our modified OpenWhisk. Only TrEnv and \name provision from
pooled snapshots. They share the restore mechanism and FS-template
and start with no pre-seeded donors, so their difference,
\emph{TrEnv+FS} versus \emph{\name}, is the scheduling policy alone.
We omit CXLfork~\cite{cxlfork}, whose scheduling runtime is
unavailable, and Pagurus~\cite{pagurus}, which still re-runs the
target's initialization.

\noindent\textbf{Workload.}
27 function families (19 from RainbowCake, five from TrEnv's
faasd-testdriver, three CiDRE kernels) with five inputs each yield
135 functions in Python~3.11, Node.js~20, and Java~8. Traces map
Azure functions onto them, combining per-minute counts from Azure
Functions 2019~\cite{serverless} with within-minute patterns from
2021~\cite{harvested}. On the testbed we replay traces at a nominal
10 and 20 requests/s, each with a 5-minute warm-up and 60 minutes
of measurement. The two traces map different Azure functions, so the
higher load is a heavier workload, not the same requests doubled.
All policies see identical arrivals, and all snapshots are published
before replay.
 
\noindent\textbf{Metrics.}
Each function's SLO is $D_f = 5\,m_f$, where $m_f$ is its warm
response median from separate profiling. Prior work uses 1.15 to
5$\times$~\cite{ensure,cypress,fifer}. We adopt Fifer's 5$\times$
and tighten it to 3$\times$ in \S\ref{sec:eval-sensitivity}. A
request meets its SLO if a correct response returns within $D_f$ of
its scheduled arrival. The
\emph{SLO satisfaction rate} is the share of requests that meet
their SLO, weighting every function equally. \emph{Memory footprint}
is the local memory that instances occupy.

\subsection{End-to-End Comparison at Two Loads}
\label{sec:eval-system}

\emph{Does \name keep fewer instances and less memory than existing policies without giving up SLOs?}
Figure~\ref{fig:eval-system} compares the six policies on eight
invokers with 32\,GiB each, at 10 and 20 requests/s.
Unmodified OpenWhisk fails a large share of its requests,
especially at 20 requests/s, so we show its results for reference
only and do not consider them reliable. This is also why we stop at
20 requests/s. The simulator covers heavier loads
(\S\ref{sec:eval-scale}).
 
\noindent\textbf{Instances and memory.}
\name keeps under a quarter of TrEnv+FS's instances, 4.4$\times$
and 4.3$\times$ fewer at 10 and 20 requests/s
(Figure~\ref{fig:eval-system}a). For this comparison we add to each
invoker's footprint an equal share of the snapshots in the CXL
pool, so that a system relying on the pool pays for it. Even so,
\name's footprint is 24\% and 27\% smaller than TrEnv+FS's, and
3.5$\times$ and 2.2$\times$ smaller than that of CiDRE, which keeps
no snapshots. The difference lies in what happens after a burst. A
Warm-bound function keeps only as many idle instances as its recent
arrivals need, and \name retires those above this target after
10 seconds idle (\S\ref{sec:routing}). Other idle instances stay
until a request takes them as donors or needs their memory.
TrEnv+FS never retires an idle instance by age, so the instances a
burst creates stay until they are repurposed or evicted. The cost
is more restores, 2.71\% and 2.93\% of requests against 1.62\% and
1.60\%, not counting repurposing, because fewer idle instances are
left to reuse (Figure~\ref{fig:eval-system}d). \name restores only
Free functions, whose restore meets their SLO by definition, so
these restores do not cost SLOs.
 
\noindent\textbf{SLOs.}
These savings do not cost SLOs. \name's satisfaction rate is
81.82\% at 10 requests/s and 82.17\% at 20 requests/s,
comparable to TrEnv+FS's 79.26\% and 80.49\% and above
CiDRE's 74.34\% and 77.07\%
(Figure~\ref{fig:eval-system}d). TrEnv+FS is the only baseline
this close at 10 requests/s, Flame and RainbowCake meet only
70.6\% and 67.7\%.
 
\noindent\textbf{Latency.}
Fewer instances do not cost latency. \name's mean and tail are both
lower. We normalize each request to its function's warm median and
weight every function equally, so that a few frequently invoked
short functions do not dominate (Figure~\ref{fig:eval-system}b).
\name's mean is about a quarter of TrEnv+FS's at 10 requests/s
(4.71$\times$ against 18.60$\times$) and about half at 20 requests/s
(6.33$\times$ against 13.55$\times$). Its P99 is about a tenth and a
fifth of TrEnv+FS's (49.72$\times$ against 482.19$\times$, and
56.57$\times$ against 263.28$\times$). These ratios are large
because many functions run in under 10\,ms when warm, so a 100\,ms
wait already counts as more than 10$\times$. In absolute terms,
\name's request-weighted P99 is also lower, 2.33 and 3.10\,s against
10.05 and 8.73\,s for TrEnv+FS (Figure~\ref{fig:eval-system}c).
The shorter tail comes from load-aware placement, which keeps a
burst from queueing on one home invoker while others sit idle.
Pinning each function to its home invoker raises the P99 from 3.1
to 14.9\,s (\S\ref{sec:eval-ablation}).
 
\subsection{Isolating FS-template}
\label{sec:eval-fs}
 
\begin{figure}[t]
  \centering
  \includegraphics[width=\linewidth]{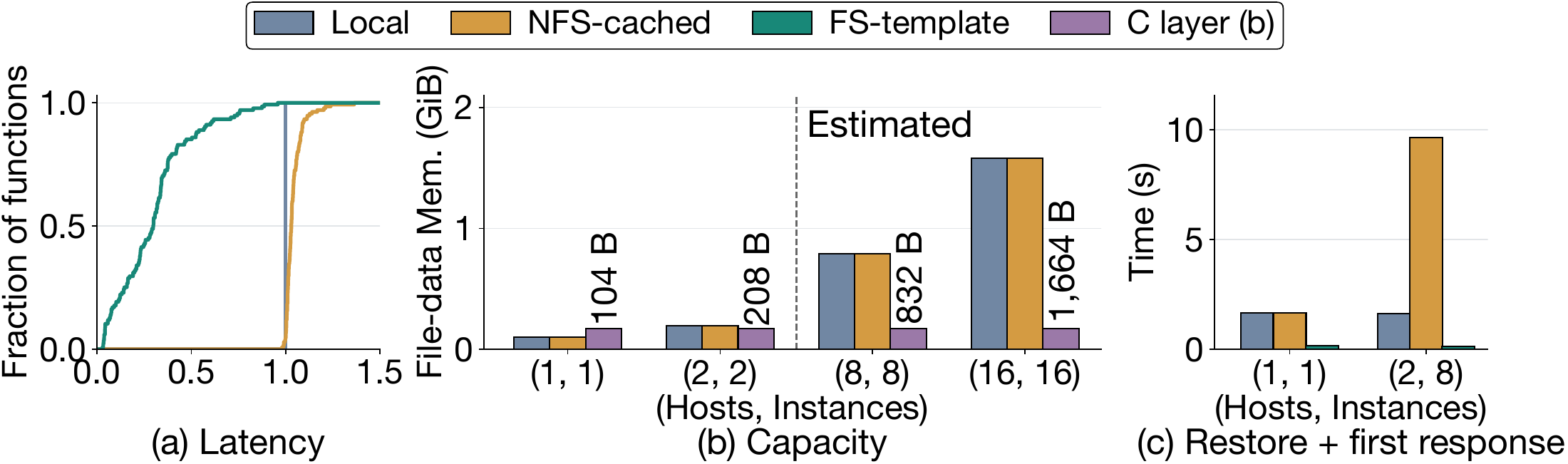}
  \caption{FS-template evaluation.
  (a) Latency relative to Local over 135 functions.
  (b) sa-v2 file-data memory, including shared C.
  (c) Measured restore plus first-response latency for sa-v2.}
  \label{fig:eval-filesystem}
\end{figure}
 
\emph{When does sharing across machines offset FS-template's
memory cost?}
FS-template places initialized file state in a resident CXL
C layer before requests arrive. This consumes pool capacity,
including allocation overhead, but lets machines share one copy
instead of retaining separate file caches. We compare it with two
baselines that keep the initialized files outside the pool:
\emph{Local}, on the restoring machine's own filesystem, and
\emph{NFS}, on a server reached over the 1\,Gbit/s link. We count
local file data and shared C, excluding Local/NFS backing files on
storage, since the comparison concerns memory capacity.
 
Figure~\ref{fig:eval-filesystem}(a) compares restore plus first
response over 135 functions, using one instance at a time.
Each measurement follows an untimed restore and invocation,
so Local/NFS also benefit from warmed caches.
Runtime image, inputs, memory limits, and initialized files
are matched. Process snapshots are captured separately.
FS-template is faster than Local for all 135 functions, with
at least half at or below 0.298$\times$ Local latency.
 
Figure~\ref{fig:eval-filesystem}(b--c) reports a separate
experiment on sa-v2, a Python sentiment-analysis function, with
Local/NFS files pre-read and memory recorded after additional
warm calls, excluded from latency timing. At one machine and one
instance, Local/NFS use 101.09\,MiB, while FS-template uses
176\,MiB of C plus 104 bytes of L, consuming more memory.
With two machines and eight instances,
Local/NFS grow to 202.17\,MiB, whereas FS-template retains
one 176\,MiB C plus 832 bytes of L. Sharing across machines
thus offsets the additional C allocation for this function.
 
Figure~\ref{fig:eval-filesystem}(b) shows one instance per machine.
The third and fourth bars report L alone and C + L, respectively.
Configurations are written as (machines, total instances). Only
$(1,1)$ is measured directly $(2,2)$, $(8,8)$, and $(16,16)$ are
estimated. With an unchanged working set and one C shared
across all machines, eight and sixteen machines require 808.69 and
1,617.38\,MiB for Local/NFS, versus approximately 176\,MiB
for FS-template. The advantage grows with machines sharing the
same template, not simply instances sharing one machine.
The machine count needed to offset C depends on the workload
Estimates exclude additional overheads at larger machine counts.
All memory figures exclude heap, common runtime caches, and kernel
overhead.
 
Figure~\ref{fig:eval-filesystem}(c) reports measured latency
for $(1,1)$ and $(2,8)$, with four instances per machine in the
latter. FS-template takes 162 and 133\,ms, versus Local's 1,661 and
1,632\,ms and NFS's 1,661 and 9,639\,ms. FS-template therefore
reduces restore and first-response latency after preparation, at
the cost of keeping C in memory.
 
\begin{figure}[t]
  \centering
  \includegraphics[width=\columnwidth]{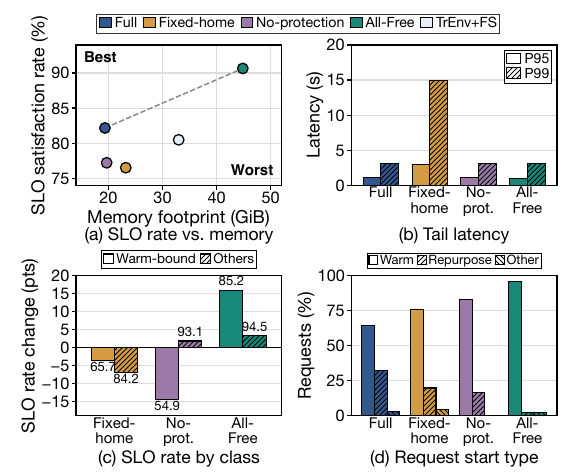}
  \caption{Policy ablations at 20~requests/s on eight invokers:
(a)~SLO satisfaction rate against memory footprint.
(b)~P95 and P99 latency.
(c)~change in satisfaction rate from Full, by function class.
(d)~request start type.}
  \label{fig:ablation-hw}
\end{figure}
 
\subsection{Explaining Policy Decisions}
\label{sec:eval-ablation}
 
\emph{What does each decision of function-aware scheduling (\S\ref{sec:routing}) trade?}
We disable one decision at a time and compare each variant with the
full policy, \emph{Full}, on the 20 requests/s trace
(Figure~\ref{fig:ablation-hw}). \emph{Fixed-home} pins each
function to one hashed invoker, \emph{No-protection} removes
warm-target protection and class-based priority when choosing
donors and reclaiming memory, and \emph{All-Free} treats every
function as Free. Memory here is the footprint summed over the
eight invokers, without the pooled snapshots, which every variant
shares. Removing placement or protection lowers the satisfaction
rate by 5.7 and 5.0 points at a similar or larger footprint, while
removing classification raises it by 8.5 points at 2.3$\times$ the
memory (Figure~\ref{fig:ablation-hw}a). TrEnv+FS has a lower rate
than both Full and All-Free, with a footprint between them. For the
class breakdown, we fix the 56 Warm-bound functions and the 79
others by Full's classification at the start of measurement.
 
\noindent\textbf{Placement.}
Fixed-home raises the tail the most: its P99 rises from 3.1 to
14.9\,s (Figure~\ref{fig:ablation-hw}b), although its warm reuse
\emph{increases} from 64.6\% to 75.8\%
(Figure~\ref{fig:ablation-hw}d). More warm reuse therefore does not
mean lower latency. Pinning removes the option of serving a burst
on another invoker and exposes the locality--balance trade-off of
\S\ref{sec:motivation-tradeoff} on hardware. Full keeps this option
because any invoker can provision from the pooled snapshots
(\S\ref{sec:motivation-opportunity}). The larger loss falls on the
79 other functions, whose rate falls from 91.3\% to 84.2\%, against
69.3\% to 65.7\% for the Warm-bound functions
(Figure~\ref{fig:ablation-hw}c).
 
\noindent\textbf{Protection.}
No-protection has similar P95/P99 latency and memory to Full, yet
loses 5.0 points of satisfaction rate. Figure~\ref{fig:ablation-hw}c
shows where: Warm-bound functions fall from 69.3\% to 54.9\%, while
the others rise from 91.3\% to 93.1\%. Counter-intuitively, Full
repurposes nearly twice as often, on 32.5\% of requests against
16.9\% (Figure~\ref{fig:ablation-hw}d). A Free or Donor-bound
function takes another function's idle instance, so one repurposing
can lead to the next, whereas a Warm-bound function waits for a warm
instance and takes no one's. Protection keeps donor demand among the
functions that pass it on. Without it, part of that demand lands on
Warm-bound functions and stops there. All-Free, which never retires
an idle instance, serves the same Warm-bound functions at 85.2\%.
Full recovers 14.4 of the 30.3 points between No-protection and
All-Free with 43\% of All-Free's memory.
 
\noindent\textbf{Classification.}
All-Free removes the class-dependent restrictions but keeps warm
reuse, restore, and repurposing. At this budget it reaches 90.6\%
with 95.6\% warm reuse and only 2.3\% repurposing, but its footprint
is 44.9\,GiB, 36\% more than TrEnv+FS's. It resembles Retain in
\S\ref{sec:motivation-opportunity}, whereas Full behaves closer to
Release: its footprint is 41\% smaller than TrEnv+FS's, at a
satisfaction rate of 82.2\% against 80.5\%. Classification thus
trades retained warm capacity for memory. About 78\% of the
8.5-point gap between All-Free and Full comes from the Warm-bound
functions, which Full protects only up to their warm targets.

\begin{figure}[t]
  \centering
  \includegraphics[width=1.03\linewidth]{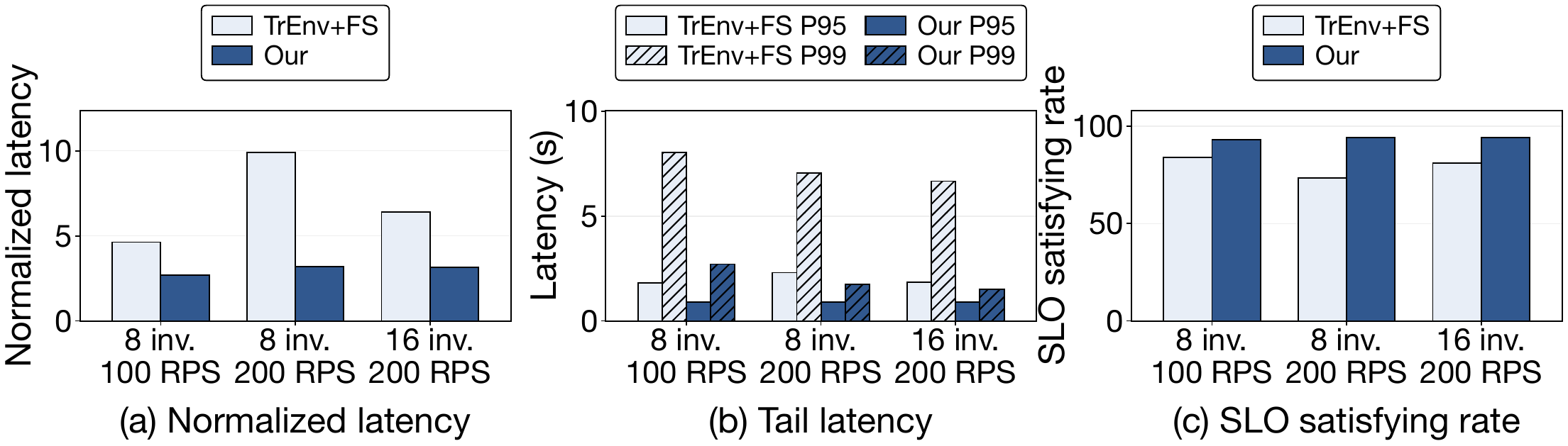}
  \caption{Scaling with cluster size:
  (a) mean normalized latency, (b) P95/P99 latency,
  and (c) SLO satisfaction rate.}
  \label{fig:eval-scale}
\end{figure}
 
\subsection{Scaling and SLO Sensitivity}
\label{sec:eval-sensitivity}
 
Our testbed has only eight invokers and stops at 20 requests/s
(\S\ref{sec:eval-system}), so we study larger clusters and a
tighter SLO with a discrete-event simulator. It runs the same
policies as the prototype, with per-method costs measured on the
testbed. Execution and initialization share each invoker's cores,
while sandbox creation, restore, and repurposing keep their
measured times. We build traces as in
\S\ref{sec:eval-methodology} at a nominal 100 and 200 requests/s
and run them on invokers with 32 cores and 128\,GiB. The simulator
tracks only the instances' declared memory limits, not their
footprint, so we report no memory results from it, and we read its
results as relative comparisons, not absolute performance.
 
\noindent\textbf{Scaling.}
\label{sec:eval-scale}
\emph{Does the policy advantage persist as the cluster grows?}
We run eight invokers at 100 and 200 requests/s and sixteen at
200 requests/s. \name keeps lower mean and tail latency in every
configuration (Figure~\ref{fig:eval-scale}). At eight invokers and
100 requests/s, \name's mean normalized latency is $2.68\times$,
against $4.63\times$ for TrEnv+FS. At 200 requests/s, doubling the
invoker count from eight to sixteen improves TrEnv+FS from
$9.89\times$ to $6.39\times$, while \name stays near $3.2\times$
(3.19 to 3.17). More invokers narrow the gap in mean latency, but
\name keeps a much lower tail. At sixteen invokers, \name's
satisfaction rate is 94.2\%, against 81.2\% for TrEnv+FS.

\begin{figure}[t]
  \centering
  \includegraphics[width=0.95\linewidth]{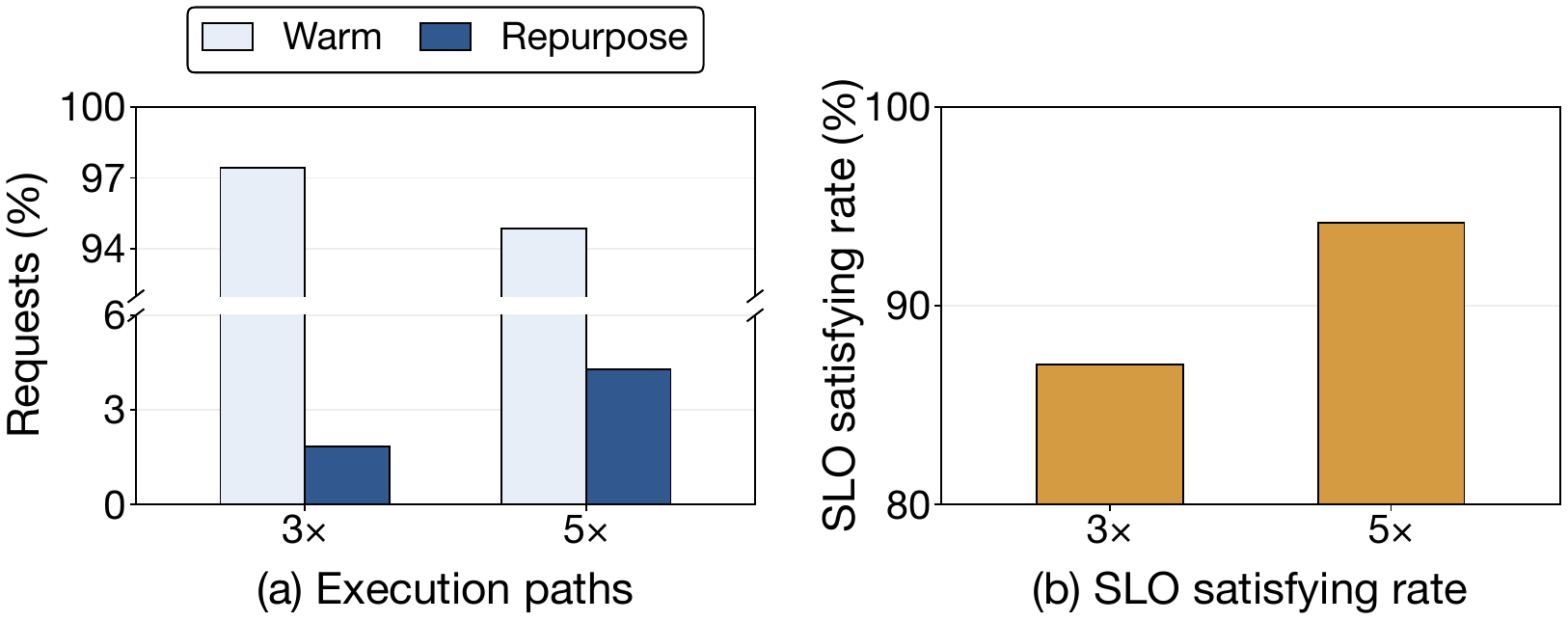}
  \caption{\name's sensitivity to the SLO multiplier
  at 200 requests/s on eight invokers:
  (a) shares of requests served warm and by repurposing.
  (b) SLO satisfaction rate.}
  \label{fig:eval-sensitivity}
\end{figure}
 
\noindent\textbf{SLO sensitivity.}
\emph{Does the result hold under a tighter SLO?}
We replay the 200 requests/s trace on eight invokers with
$D_f=3m_f$, keeping arrivals, resources, and the warm reference
$m_f$ unchanged. The default $5m_f$ point is the scaling result
above (Figure~\ref{fig:eval-sensitivity}). A tighter SLO leaves
less slack, so fewer functions can meet it with a snapshot method:
the share of requests served warm rises from 94.9\% to 97.4\%, and
repurposing falls from 4.3\% to 1.8\%. \name's satisfaction rate
drops from 94.2\% to 87.0\%. TrEnv+FS's decisions do not depend on
the SLO, so we rescore its run at $3m_f$, and its rate drops from
73.5\% to 64.8\%. The tighter SLO lowers both, but \name keeps its
lead by serving more requests warm.

\section{Conclusion}

This paper presents \name, an SLO-aware serverless system that makes initialized function state a shared resource over CXL pooled memory. \name shares immutable snapshots safely across hosts without hardware coherence, restores initialized files together with process memory through FS-template, and lets each function's latency SLO decide how requests are provisioned and which idle instances are kept. On a real multi-host CXL prototype, \name keeps over 4$\times$ fewer instances and up to 27\% less local memory than the state-of-the-art system, while reducing tail latency without sacrificing SLO satisfaction.

\bibliographystyle{IEEEtran}
\bibliography{ref}

\end{document}